\documentclass[10pt,letterpaper]{article}
\usepackage[top=0.85in,left=2.75in,footskip=0.75in]{geometry}

\usepackage{amsmath,amssymb}

\usepackage{changepage}

\usepackage{makecell}

\usepackage{textcomp,marvosym}

\usepackage{cite}

\usepackage{nameref,hyperref}

\usepackage[right]{lineno}

\usepackage[nopatch=eqnum]{microtype}
\DisableLigatures[f]{encoding = *, family = * }

\usepackage[table]{xcolor}

\usepackage{array}

\newcolumntype{+}{!{\vrule width 2pt}}

\newlength\savedwidth

\raggedright
\usepackage[aboveskip=1pt,labelfont=bf,labelsep=period,justification=raggedright,singlelinecheck=off]{caption}

\makeatletter
\renewcommand{\@biblabel}[1]{\quad#1.}
\makeatother

\usepackage{lastpage,fancyhdr,graphicx}
\usepackage{epstopdf}
\fancyheadoffset[L]{2.25in}
\fancyfootoffset[L]{2.25in}
\begin{document}
\vspace*{0.2in}

\begin{flushleft}
{\Large
\textbf\newline{Reproducibility in Machine-Learning research in engineering: Practices, Barriers, and policy preferences} 
}
\newline
\\
Gerald Schweiger\textsuperscript{1,2,3 \Yinyang},
Christoph Schlager\textsuperscript{1},
Thomas Hirsch\textsuperscript{3},
Nilüfer Atman Uslu \textsuperscript{4},
Jana Lasser\textsuperscript{5}, 
Adil Mukhtar\textsuperscript{3}

\bigskip
\textbf{1} Metascience TU Wien, TU Wien, Vienna, Austria
\\
\textbf{2} Complexity Science Hub, Vienna, Austria
\\
\textbf{3} Intelligent Buildings and Systems Group, TU Wien, Vienna, Austria
\\
\textbf{4} Buca Faculty of Education, Dokuz Eylül University, İzmir, Türkiye
\\
\textbf{5}  IDea Lab, University of Graz, Graz, Austria
\\
\bigskip

%
%
\Yinyang Corresponding author





gerald.schweiger@tuwien.ac.at 

\end{flushleft}
\section*{Abstract}
Although reproducibility has received increasing attention in Machine Learning (ML) research, little is known about how researchers perceive reproducibility practices, barriers, and institutional policies.
We surveyed 588 researchers who had published ML research in engineering-related fields to examine their experiences with reproducing published research, sharing and reusing computational artifacts and datasets, perceived barriers, and support for stronger reproducibility requirements.
Two-thirds of respondents reported having attempted to reproduce results from another study. 
Insufficient documentation was the most frequently reported barrier to artifact reuse.
Computer scientists reported more frequent reproduction, artifact reuse, and public sharing than researchers from engineering disciplines, whereas no consistent differences were observed across career stages. 
More than 70\% supported stronger reproducibility requirements from journals, conferences, funding agencies, and research institutions. 
These requirements should address not only whether research artifacts are available, but also whether they are documented, accessible, executable, and practical to reuse.


\section*{Introduction}
Artificial intelligence (AI) is becoming increasingly embedded in scientific research, while investment in AI methods and infrastructure has expanded rapidly, reflecting expectations that these technologies will have broad and lasting effects on science and society \cite{maslej2025artificial}.
Many AI studies rely on computational workflows whose critical implementation details extend beyond what can be communicated in a traditional manuscript.
Independent verification often depends on access to the underlying code, data, models, and computational infrastructure \cite{semmelrock2025reproducibility}.
Despite broad agreement on the importance of reproducibility, there is little agreement on its terminology. 
Much of the literature on reproducibility has focused on conceptual definitions, normative recommendations, and technical solutions. Less attention has been paid to how researchers themselves perceive reproducibility, including the barriers, incentives, and practical constraints that shape reproducible research practices. 
Survey evidence is available from several research communities, including biomedical research \cite{cobey2024biomedical}, natural language processing \cite{thomson2025evolving}, and cross-disciplinary samples \cite{chakravorti2025reproducibility}.
Researchers’ perceptions of reproducibility may differ across disciplines because the barriers to, and incentives for, reproducible research are not uniform. 
Privacy and data-protection requirements, proprietary restrictions, security concerns, and dual-use risks may constrain sharing in some fields, whereas disciplinary norms, publication practices, and reward structures may shape whether researchers invest in sharing, documentation, reuse, and replication.
AI comprises multiple methodological paradigms, including symbolic and Machine-Learning (ML) approaches, each with distinct reproducibility challenges.
In engineering research, ML has become the predominant AI approach and is therefore the focus of this study.
\subsection*{Background}
The terms repeatability, replicability, and reproducibility are used inconsistently across computational research, often diverging from terminology established in the experimental sciences \cite{plesser2018reproducibility, gundersen2021fundamental}.
Goodman et al. proposed a conceptually neutral framework that distinguishes reproducibility according to what is being reproduced rather than the terminology used \cite{goodman2016does}. 
They define methods reproducibility as providing sufficient detail about procedures and data so that the same procedures can be repeated; results reproducibility as obtaining the same results from an independent study using procedures as closely matched to the original study as possible; and inferential reproducibility as drawing the same conclusions from either an independent replication of a study or a reanalysis of the original study. 
Gundersen and colleagues further refined reproducibility for computational and AI research by distinguishing three degrees of reproducibility and four reproducibility types \cite{gundersen2018state,gundersen2021fundamental}. 
The three degrees distinguish whether independent investigators reproduce the same outcome, the same analysis despite different outcomes, or the same interpretation despite differences in both outcomes and analyses.
The four reproducibility types distinguish the documentation shared with independent investigators, ranging from textual descriptions alone to complete sharing of the experiment, including code, data, and documentation.

Building on this emphasis on transparency and documentation, the AI community has developed reporting checklists to improve the reporting and assessment of reproducibility \cite{gundersen2021fundamental, desai2025reproducibility, pineau2021improving}.

The growing emphasis on reproducibility has also attracted criticism. 
Drummond argued that the mainstream definition of reproducibility “is not now, nor has it ever been, an essential part of science” and that “submitting code with every paper, in whatever language, for whatever system, will simply result in an accumulation of questionable software” \cite{drummond2018reproducible}. 
In his view, rerunning the same code on the same data demonstrates computational consistency but does not establish that the underlying scientific finding is robust, generalizable, or correct. 
He further argued that mandatory code sharing increases reviewer workload, encourages compliance-based rather than scientific evaluation, and provides limited benefit because most shared code is unlikely to be reused.
These claims have been challenged.
Plesser \cite{plesser2018reproducibility} argued that preserving computational artifacts remains essential because successful re-execution enables researchers to build on previous work, while failed re-execution can help identify software errors, implementation differences, and other sources of irreproducibility . 
Similarly et al. \cite{baggerly2009deriving} demonstrated how access to code and data was critical for identifying errors in high-profile biomedical studies, illustrating the value of shared computational artifacts for identifying errors and validating published findings. 
These arguments are especially relevant for AI research, where independent verification often depends on access to the computational artifacts underlying published findings \cite{gundersen2021fundamental}.

\subsection*{Main contribution}
This study surveys authors of ML research in engineering-related fields about their reproduction experiences, artifact and dataset sharing and reuse, perceived barriers, and views on reproducibility policies.
Anonymised respondent-level data and analysis code are openly available at \url{https://github.com/Metascience-TU-Wien/reproducibility-ai-engineering-survey}.

\section*{Method}
We conducted an online cross-sectional survey of researchers who had published a paper in the field of ML in engineering.

\subsection*{Sampling and participant recruitment}
To identify potential survey participants, we searched Scopus for open access journal articles published between 2016 and 2026 that applied ML methods in engineering-related fields. 
Articles were identified through a search query targeting ML-related and engineering-related keywords (the search query is available in the accompanying GitHub repository).
open access articles were required because the automated extraction of author email addresses relied on access to the full text of each publication.
The search identified 86,138 articles.

Institutional limits on outbound email volume constrained the scale of recruitment by requiring invitations to be distributed in batches. A recruitment target of approximately 500 completed responses was established based on conservative response-rate estimates and the sample sizes achieved in similar survey studies \cite{chakravorti2025reproducibility, thomson2025evolving}.  
The identified articles were processed in randomized order using an automated Python pipeline.
For each article, we attempted to retrieve an open access full-text PDF using Unpaywall \cite{dhakal2019unpaywall} and, if this was unsuccessful, OpenAlex \cite{priem2022openalex}. 
Author email addresses were extracted from the downloaded PDFs using the PyMuPDF Python library. 
Candidate email addresses were identified using regular expressions after text normalization.
To improve response rates and reduce the likelihood that invitations would be perceived as unsolicited email, we personalised survey invitations using author names obtained from OpenAlex (e.g., ``Dear [Name]’’). 
Where multiple  email addresses were available, we matched addresses to authors using heuristic rules based on email-address patterns and author metadata. 
When heuristic matching was inconclusive, we used a large language model (Anthropic Claude API \cite{anthropic2026claudeapi}) to identify the most plausible author–email matches. 

\subsection*{Biases}
\subsubsection*{Open Access}
Restricting recruitment to authors of open access publications may have introduced selection bias because these researchers may differ from authors publishing in closed access venues, including in their attitudes toward openness and reproducibility \cite{dalton2020attitudes, segado2018attitudes}. 
To characterize this selection, we compared the open access publishing histories of authors identified through open access and closed access publications. 
The searches identified 86{,}138 open-access and 93{,}890 closed-access papers. 
We randomly sampled 10{,}000 papers from each set, yielding 45{,}525 author instances from open access papers and 39{,}665 from closed access papers. 
These corresponded to 45{,}513 unique authors in the OPEN sample and 39{,}659 in the CLOSED sample, with 2{,}437 authors appearing in both.
Using the Scopus API \cite{elsevier2026scopusapi}, we retrieved the complete publication history for each unique author and computed a career open access fraction, defined as the proportion of indexed publications published as open access.

\subsubsection*{Career Stage}
A second potential source of bias is the overrepresentation of researchers at particular career stages. 
To assess this, we used academic age (years since first indexed Scopus publication), calculated both at the year of publication and as of 2026, the survey year. 
Because academic position cannot be reliably inferred from bibliometric data, we approximated early-career status using academic age, defining early-career researchers (ECRs) as authors with an academic age of $\leq 5$ years \cite{frandsen2024defining}. 
In the survey, career stage was measured by self-reported professional position, with PhD students and postdoctoral researchers classified as early-career. 
Because academic age reflects publication history rather than employment status, comparisons between these measures should be interpreted cautiously.

\subsection*{Survey}
The survey was conducted online using LimeSurvey hosted at TU Wien and required approximately 10 minutes to complete. 
Participants were first asked a screening question to confirm authorship of an ML paper in an engineering discipline, followed by questions on their field of research and current professional position.
They were then asked about their experiences with reproducing published ML research, reusing artifacts and datasets from prior work, and sharing artifacts and datasets from their own research. 
Additional questions examined perceived barriers to artifact reuse and sharing, as well as attitudes toward stronger reproducibility and transparency requirements imposed by journals, conferences, funding agencies, and research institutions.
Questions were presented sequentially. Most questions used multiple-choice or Likert-type response formats. 
Prior to deployment, the survey was pilot tested by four researchers not involved in the study to assess question clarity and survey flow. 
Minor revisions were made based on their feedback.

The survey provided respondents with a definition of reproducibility. 
Respondents were instructed to consider any attempt to reproduce results, irrespective of whether they used the original or newly implemented computational artifacts or the original or newly collected datasets. 
This broad definition was used intentionally to capture the full range of respondents’ reproduction experiences. 
Subsequent survey items then distinguished between specific reproduction scenarios defined by combinations of original versus new datasets and computational artifacts.

\subsection*{Ethical statement}
The survey was conducted anonymously and did not collect identifiable or sensitive personal data. 
Prior to the study, the TU Wien Research Ethics Office was consulted and confirmed that ethics committee review was not required. 
Participants received study and data protection information before providing informed consent.

\subsection*{Data analysis}
Survey responses were screened for eligibility, completeness, and response quality prior to analysis. 
Respondents who indicated that they had not authored a ML paper in an engineering discipline were excluded. 
Only complete responses were retained for analysis.
To identify potentially careless responding, we applied four pre-specified screening criteria: straightlining, long-string responding, low intra-individual response variance ($< 0.20$), and excessive midpoint responding ($> 80\%$ of answered items) \cite{curran2016methods, kim2019straightlining}. 
Respondents meeting any criterion were excluded from the analytical sample.

Primary analyses were descriptive and are reported as response frequencies and percentages. Differences by research field and career stage were examined using proportional-odds ordinal regression.
For research field, we compared respondents whose primary field was Computer Science with those whose primary field was an engineering discipline. 
Respondents classified as Other were retained in descriptive summaries but were not included in subgroup comparisons because this category combined heterogeneous fields.
For career stage, we compared early-career respondents, defined as PhD students and postdoctoral researchers, with all other respondents. 

\section*{Results and Discussion}
\subsection*{Study sample}
Recruitment closed once the target of approximately 500 completed responses had been reached. 
Because invitations were distributed in batches and responses continued to arrive from previously contacted researchers, the final number of completed questionnaires exceeded the recruitment target. 
By the close of recruitment, 15,940 open access articles had been processed. 
Of these, 1,785 (11.2\%) were excluded because their PDFs were corrupted or could not be processed, leaving 14,155 articles from which author contact information could be extracted. 
No email address was identified in 4\% of processed papers. One email address was identified in 52\% of papers, two in 18\%, three in 9\%, four in 6\%, five in 4\%, and more than five in 6\%. 
A total of 26,037 personalised survey invitations were sent, of which 22,372 were successfully delivered. 
We received 962 responses, corresponding to a response rate of 4.3\% based on successfully delivered invitations.
We excluded 172 respondents who had not authored a ML paper in an engineering discipline and 35 who showed no engagement beyond the landing page (zero page progress), leaving 755 eligible respondents. 
Among these, 604 completed the survey. 
Sixteen respondents met at least one pre-specified response-quality criterion.

\begin{figure}[!ht]
\centering
\includegraphics[width=0.9\textwidth]{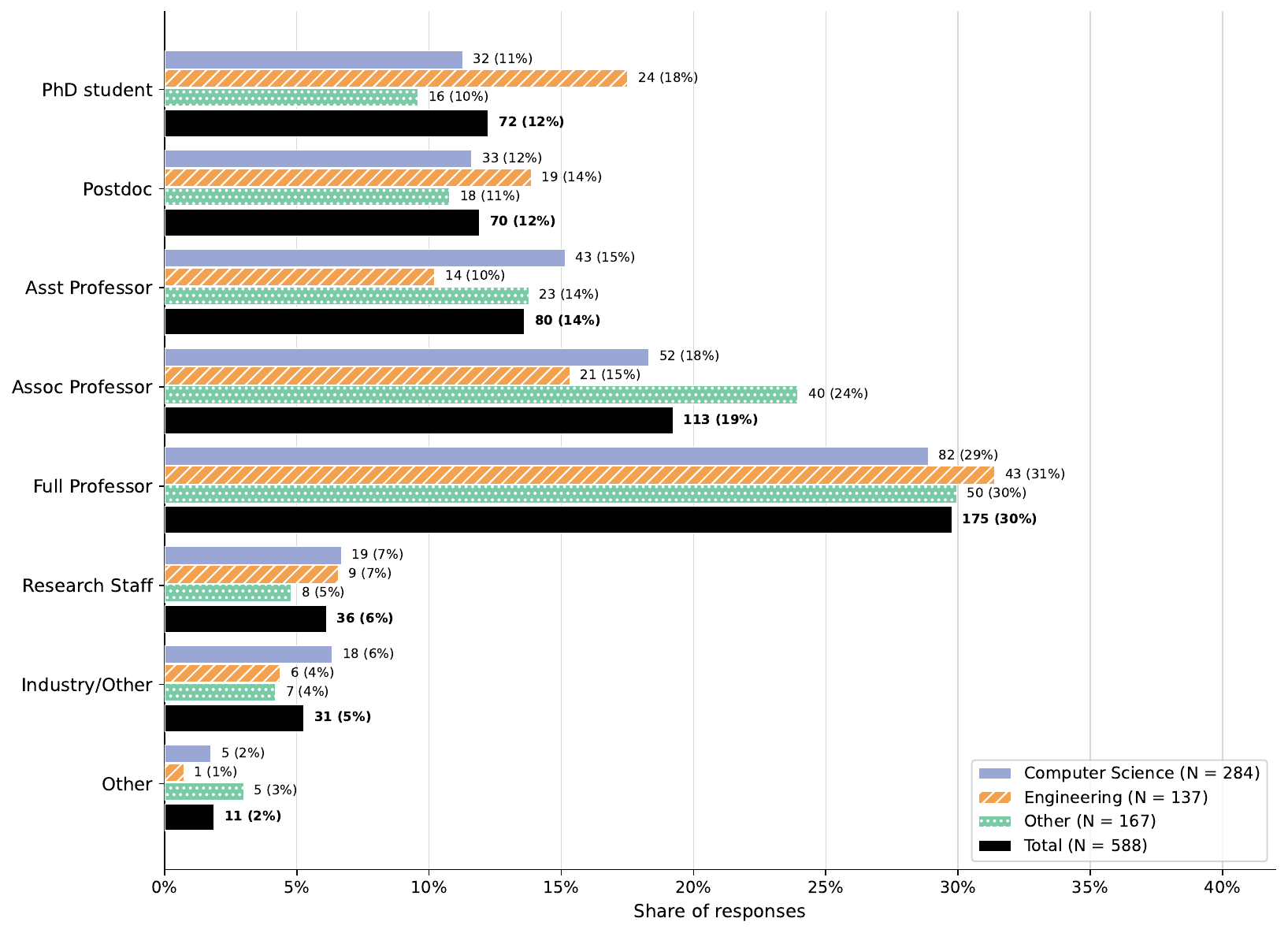}
\caption{Career-stage distribution by research field. Bars show the number and percentage of respondents within each career-stage category for Computer Science, Engineering, and Other fields. Percentages are rounded to the nearest whole number.}
\label{fig:career_by_field}
\end{figure}

The final analytical sample comprised 588 respondents spanning a broad range of research fields and career stages (see Fig.~\ref{fig:career_by_field}). 
Nearly half (48\%) identified Computer Science as their primary field, 23\% identified an engineering discipline, and the remainder represented other disciplines. 
All career stages were represented, although full professors constituted the largest group (30\%).

\textbf{}

\subsection*{Bias assessment}
Authors in the OPEN sample had a higher mean share of open access publications than those in the CLOSED sample (49\% vs.\ 19\%; Table~\ref{tab:oa_bias}).
These findings suggest that the open access restricted sampling frame overrepresents researchers with stronger prior engagement in open access publishing. 
Whether this translates into differences in reproducibility attitudes or behaviours cannot be determined from the present data.

\begin{table}[ht]
\centering
\caption{Share of an author's publications that are open access, by paper access
type. Values are percentages; IQR = interquartile range. $n$ denotes unique authors
of the sampled papers (with a valid first-publication year and at least one indexed
publication).}
\label{tab:oa_bias}
\small
\begin{tabular}{lcccc}
\hline
Access & $n$ & \makecell{Mean\\(\%)} & \makecell{Median\\(\%)} & \makecell{IQR\\(\%)} \\
\hline
Open   & 45{,}513 & 49 & 44 & 26-68 \\
Closed & 39{,}659 & 19 & 16 & 5-29 \\
\hline
\end{tabular}
\end{table}
Authors associated with open access and closed access publications had similar career-stage profiles (Table~\ref{tab:earlycareer}). 
Mean academic age differed little between the OPEN and CLOSED samples, both at the time of publication (9.7 vs.\ 9.1 years) and at the time of the survey (12.8 vs.\ 12.5 years). 
The proportion of early-career researchers was similar in the two samples, both at publication (44\% vs.\ 46\%) and at the time of the survey (29\% vs.\ 27\%).

\begin{table}[ht]
\centering
\caption{Academic age and share of early-career researchers (ECRs) by paper
access type. Academic age (AA) was defined as years since first indexed Scopus
publication, computed at the year of publication ($AA_{\mathrm{pub}}$) and as of
2026, the survey year ($AA_{\mathrm{surv}}$). ECRs are authors with an academic
age $\leq 5$ years; the ECR share is reported both at the time of publication
($\mathrm{ECR}_{\mathrm{pub}}$) and as of the survey year
($\mathrm{ECR}_{\mathrm{surv}}$). $n$ denotes unique authors of the sampled papers
(with a valid first-publication year and at least one indexed publication).}
\label{tab:earlycareer}
\small
\begin{tabular}{lccccc}
\hline
Access & $n$ & \makecell{$AA_{\mathrm{pub}}$\\(years)} & \makecell{$AA_{\mathrm{surv}}$\\(years)} & \makecell{$\mathrm{ECR}_{\mathrm{pub}}$\\(\%)} & \makecell{$\mathrm{ECR}_{\mathrm{surv}}$\\(\%)} \\
\hline
Open   & 45{,}513 & 9.7 & 12.8 & 44 & 29 \\
Closed & 39{,}659 & 9.1 & 12.5 & 46 & 27 \\
\hline
\end{tabular}
\end{table}
We compared these population-level estimates with the self-reported career-stage distribution of survey respondents (Fig.~\ref{fig:career_by_field}). 
Full and associate professors comprised the largest respondent groups, whereas PhD students and postdoctoral researchers together accounted for 24\% of the sample. Compared with the OPEN author population, early-career researchers were modestly underrepresented (24\% vs.\ 29\% as of the survey year and 44\% at the time of publication; Table~\ref{tab:earlycareer}). 
We found no clear evidence that survey responses differed by career stage, suggesting that this imbalance is unlikely to have materially affected the study conclusions.


\subsection*{Experiences with reproducing published research}
\begin{figure}[!ht]
\centering
\includegraphics[width=0.9\textwidth]{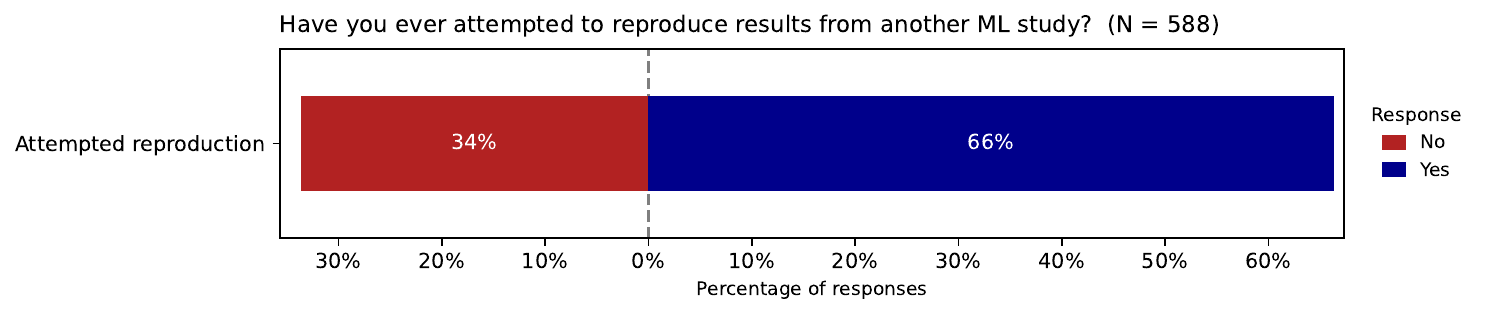}
\caption{Reported attempts to reproduce results from another ML study. Percentages show the distribution of responses among the analytical sample.}
\label{fig:repro_attempt}
\end{figure}

Two-thirds of respondents reported having attempted to reproduce results from another ML study, whereas 34\% had never done so (see Fig.~\ref{fig:repro_attempt}). 

\begin{figure}[!ht]
\centering
\includegraphics[width=0.9\textwidth]{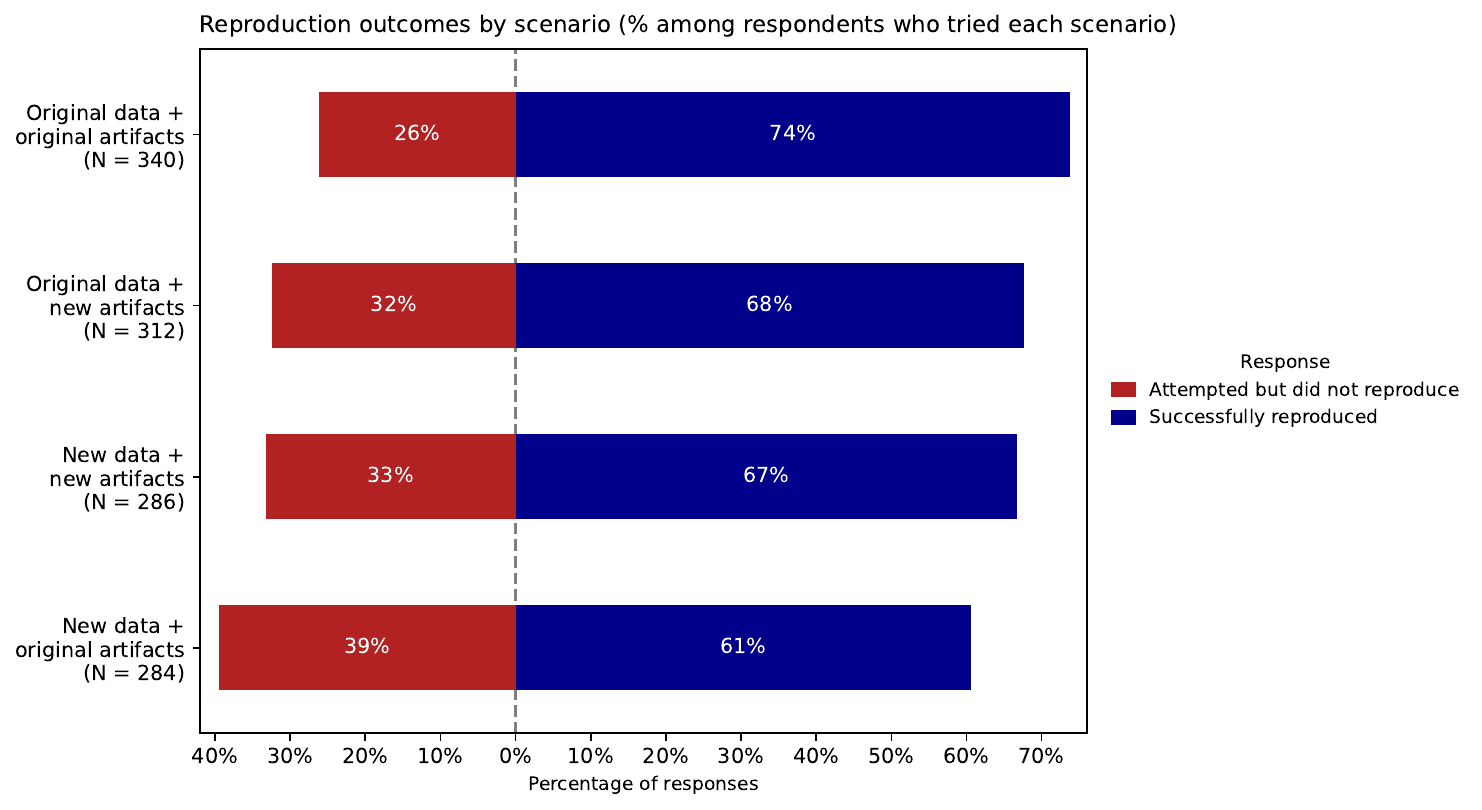}
\caption{Reported success of reproduction attempts under four combinations of original or new datasets and original or new computational artifacts.}
\label{fig:repro_scenarios}
\end{figure}

Reported success was highest when respondents used both the original dataset and the original computational artifacts (74\%; Fig.~\ref{fig:repro_scenarios}). 
Success was lower when either the dataset or the computational artifacts differed from those used in the original study (61--68\%). 
Because respondents could report multiple reproduction scenarios, these percentages should not be interpreted as between-group comparisons.

\subsection*{Artifact and dataset reuse}
\begin{figure}[!ht]
\centering
\includegraphics[width=0.9\textwidth]{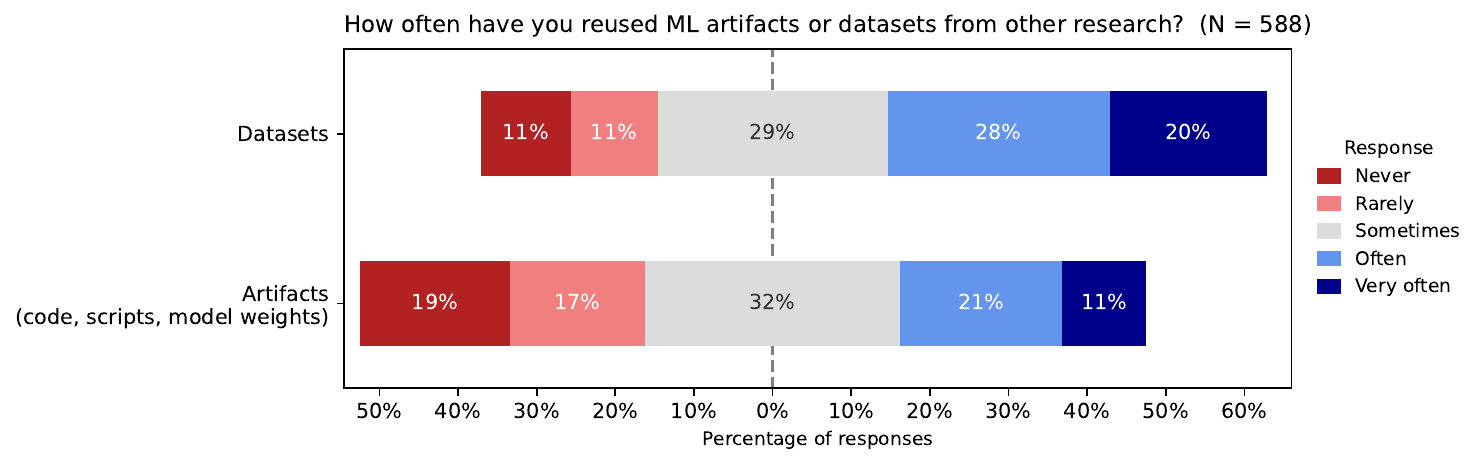}
\caption{Frequency of reusing computational artifacts and datasets from previous studies.}
\label{fig:reuse_frequency}
\end{figure}

Respondents reused datasets more frequently than computational artifacts. 
Combining the \emph{often} and \emph{very often} categories, 48\% reported reusing datasets, compared with 32\% for artifacts (see Fig. ~\ref{fig:reuse_frequency}).

\begin{figure}[!ht]
\centering
\includegraphics[width=0.9\textwidth]{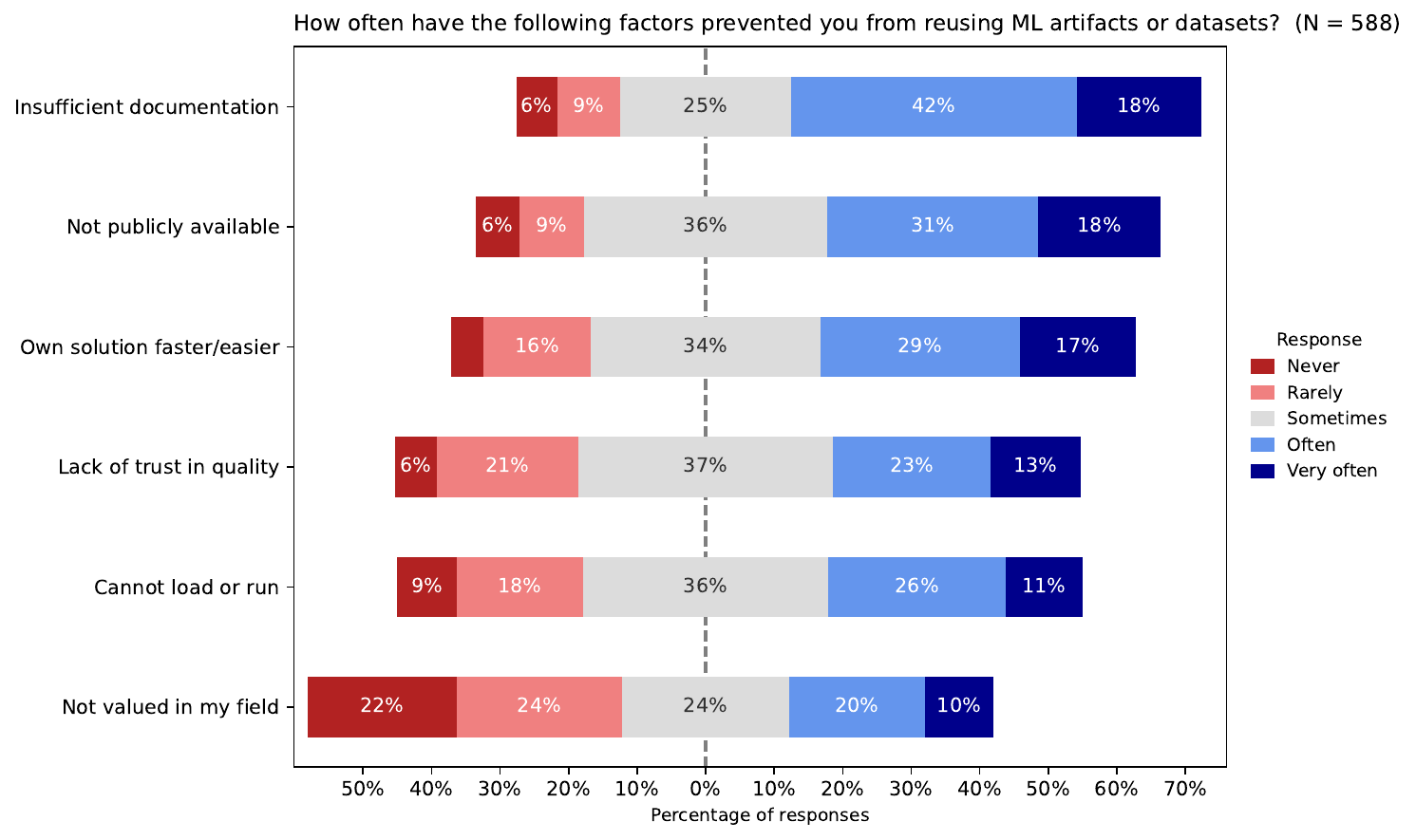}
\caption{Reported barriers to reusing computational artifacts and datasets.}
\label{fig:reuse_barriers}
\end{figure}

Barriers to artifact and dataset reuse were common (Fig.~\ref{fig:reuse_barriers}). Combining the \emph{often} and \emph{very often} response categories, insufficient documentation was the most frequently reported barrier (60\%), followed by limited public availability (49\%) and the perception that developing a new solution was faster or easier than adapting an existing one (46\%). 
Other commonly reported barriers included being unable to load or run artifacts (37\%) and lack of trust in artifact quality (36\%). 
Even the least frequently reported barrier (that reuse was not valued in the respondent's field) was reported by 30\% of respondents, and only 22\% indicated that it never prevented reuse.

\subsection*{Artifact and dataset sharing}

\begin{figure}[!ht]
\centering
\includegraphics[width=0.9\textwidth]{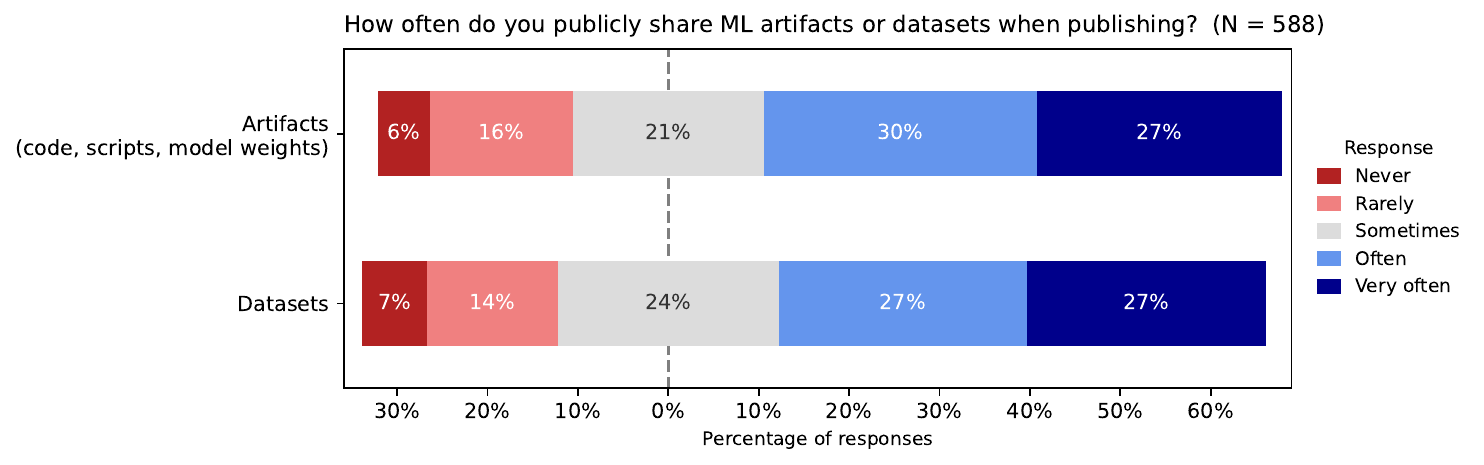}
\caption{Frequency of publicly sharing computational artifacts and datasets.}
\label{fig:share_frequency}
\end{figure}

\begin{figure}[!ht]
\centering
\includegraphics[width=0.9\textwidth]{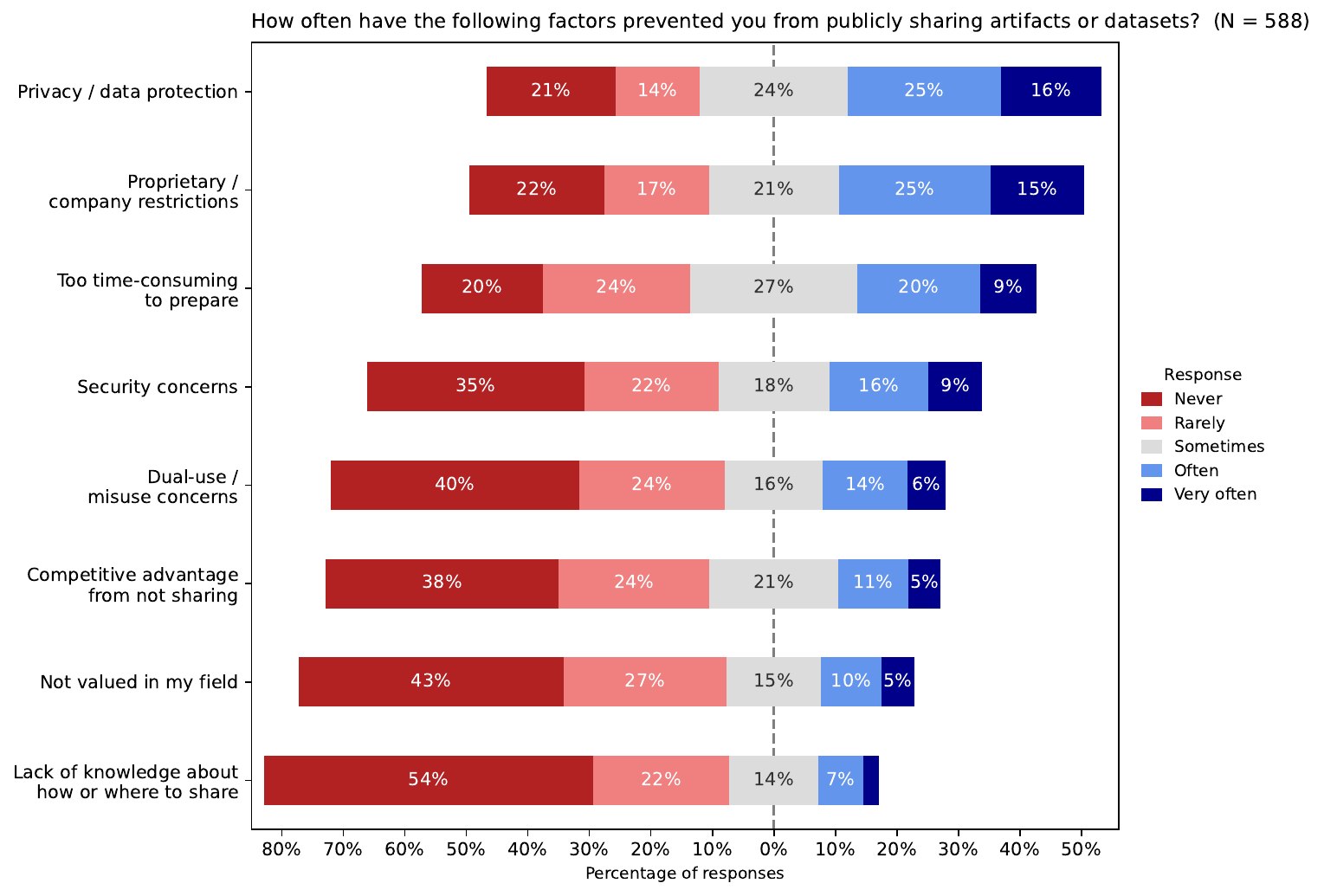}
\caption{Reported barriers to publicly sharing computational artifacts and datasets.}
\label{fig:share_barriers}
\end{figure}

Respondents reported frequent public sharing of both computational artifacts and datasets. Combining the \emph{often} and \emph{very often} categories, 57\% reported frequently sharing artifacts such as code, scripts, or model weights, and 54\% reported frequently sharing datasets (see Fig. ~\ref{fig:share_frequency}). 
Barriers to publicly sharing computational artifacts and datasets were common (Fig.~\ref{fig:share_barriers}). 
Combining the \emph{often} and \emph{very often} response categories, privacy and data-protection concerns (41\%) and proprietary or company restrictions (40\%) were the most frequently reported barriers, followed by the time required to prepare artifacts or datasets for sharing (29\%). 
Less frequently reported barriers included security concerns (25\%), dual-use or misuse concerns (20\%), competitive advantage from not sharing (16\%), the perception that sharing is not valued in the respondent's field (15\%), and lack of knowledge about how or where to share (9\%).

\subsection*{Reproducibility policies}
\begin{figure}[!ht]
\centering
\includegraphics[width=0.9\textwidth]{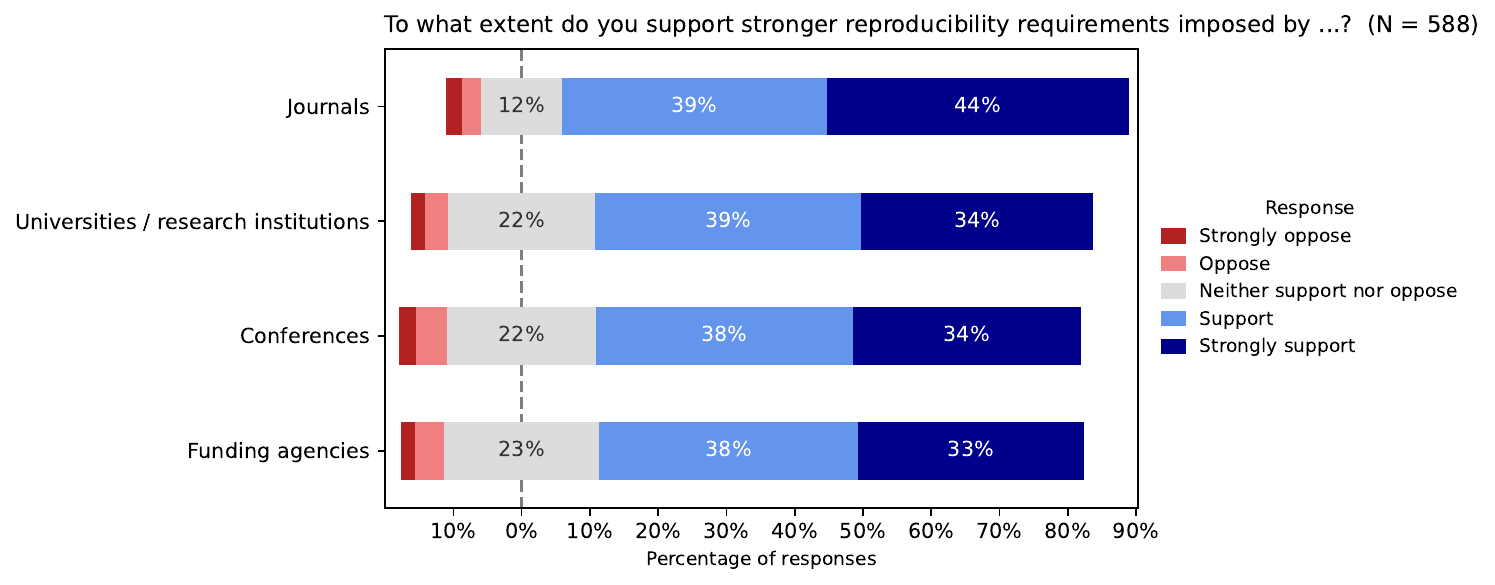}
\caption{Support for stronger reproducibility requirements from journals, conferences, funding agencies, and research institutions.}
\label{fig:institutional_support}
\end{figure}

Fig. ~\ref{fig:institutional_support} shows broad support for stronger reproducibility requirements across all institutional actors. 

\subsection*{Differences by research field and career stage}
Computer scientists were more likely than engineers to report having attempted to reproduce published work (76\% vs.\ 58\%; odds ratio 2.3, 95\% CI 1.5--3.6). 
They also reported more frequent reuse and public sharing of both datasets and computational artifacts (median 4 vs.\ 3 on the five-point scale; interquartile range 3--5 vs.\ 2--4). Consistent with these findings, ordinal regression showed higher odds of more frequent dataset reuse (odds ratio 2.7, 95\% CI 1.9--4.0), artifact sharing (2.6, 1.8--3.8), dataset sharing (1.9, 1.3--2.8), and artifact reuse (1.7, 1.2--2.5).
We found no clear evidence that reproducibility practices differed by career stage. PhD students and postdoctoral researchers were no more likely than the overall sample to report attempting reproduction (68\% vs.\ 66\%), and we observed no differences in reuse, public sharing, or perceived barriers.

\subsection*{Discussion}
Two-thirds of respondents reported having attempted to reproduce published ML research, consistent with previous surveys showing that reproduction attempts are common in both ML and other scientific disciplines \cite{thomson2025evolving, chakravorti2025reproducibility, cobey2024biomedical}. 
Although limited public availability remained a common barrier to reuse (second most frequently reported barrier), insufficient documentation was reported even more frequently. 
As discussed in the Background, whether computational artifacts should be made publicly available remains debated and may also depend on legitimate legal, ethical, commercial, or privacy considerations.
In contrast, documentation quality may be improved through clearer reporting standards, community guidelines, and greater awareness of practices that support reuse. 
This is consistent with the FAIR principles, which distinguish accessibility from reusability and emphasise that research software should be sufficiently described, executable, interoperable, and reusable \cite{barker2022introducing}. 

The COM-B framework, which conceptualizes behaviour as arising from Capability, Opportunity, and Motivation, provides a useful lens for interpreting the findings of this study\cite{michie2011behaviour}. 
Capability reflects researchers' knowledge and skills, Opportunity the external conditions that enable sharing, and Motivation the processes that influence their willingness to share. 
Accordingly, the privacy and data-protection concerns, company restrictions, and security issues identified in our study primarily reflect limitations in opportunity, whereas limited knowledge about how or where to share reflects capability. 
Similar challenges related to anonymization, legal permissions, and ethical responsibilities have been described in fields such as healthcare and in research involving human participants \cite{mcdermott2021reproducibility}. 
Respondents also reported that preparing data and computational artifacts for sharing requires considerable time and effort, consistent with previous work suggesting that publication pressures discourage researchers from investing in sharing \cite{semmelrock2025reproducibility}. 
These findings suggest that improving external conditions and researchers' capabilities may be as important as increasing their motivation to share.

Most respondents supported stronger reproducibility requirements from journals, conferences, funding agencies, and research institutions. 
This suggests that many researchers would support stronger institutional requirements for reproducible research practices. 
At the same time, policies should remain flexible enough to accommodate differences in data types, research settings, and legitimate constraints on sharing \cite{pasquetto2017reuse}.

\subsection*{Limitations}
In addition to the sampling biases described earlier, this study has several limitations.
Our findings are based on self-reported survey responses and are therefore subject to reporting biases, including social desirability bias, particularly for questions about sharing practices, which may overestimate actual sharing behaviour. 
The low response rate may have introduced non-response bias if researchers with stronger interests or greater engagement in reproducibility were more likely to participate.
Institutional limits on outbound email volume required recruitment to proceed in batches, such that only a randomly selected subset of eligible open access articles was processed during the recruitment period.

\section*{Conclusion}
This study shows that researchers applying ML in engineering-related fields frequently attempt to reproduce published work, broadly support stronger reproducibility policies, yet continue to encounter substantial barriers to reusing computational artifacts and datasets.
Researchers reported sharing computational artifacts more often than reusing them. 
Computer scientists reported more frequent reproduction, reuse, and sharing than researchers from other engineering disciplines, whereas we found no consistent differences across career stages.
Further work is needed to assess the quality, executability, and sustained usability of shared artifacts in practice, and to examine how AI-assisted coding influences the quality, sharing, reuse, and reproducibility of computational artifacts.

\section*{Supporting information}

\nolinenumbers

%
%
%
\bibliography{empirical}

\end{document}